\documentclass{article}
\usepackage{amsmath,amssymb,graphicx,booktabs,tikz,float,url,hyperref}
\usepackage[preprint]{icml2027}
\usepackage{orcidlink}
\usetikzlibrary{positioning,arrows.meta,shapes.geometric}
\icmltitlerunning{Investment Allocations and GDP Share Changes}
\begin{document}
\twocolumn[
\icmltitle{Do Investment Allocations Add Predictive Information About GDP Share Changes?}
\begin{icmlauthorlist}
\icmlauthor{Stephanie Daniella Hernandez Prado
\orcidlink{0000-0003-3161-1480}}{ua}
\icmlauthor{Ha Nguyen}{ua}
\icmlauthor{Elena Yin\orcidlink{0009-0004-5551-7696}}{ua}
\icmlauthor{Yuning Bao\orcidlink{0009-0001-9032-9728}}{ua}
\end{icmlauthorlist}

\icmlaffiliation{ua}{Department of Mathematical and Statistical Sciences, University of Alberta, Edmonton, Canada}
\vskip 0.3in
]

\icmlcorrespondingauthor{Stephanie Daniella Hernandez Prado}{stephanie.daniella2001@gmail.com}

\icmlcorrespondingauthor{Ha Nguyen}{ }

\icmlcorrespondingauthor{Elena Yin}{elenayin625@gmail.com}

\icmlcorrespondingauthor{Yuning Bao}{bao8@ualberta.ca}

\icmlkeywords{GDP, LASSO, Game Theory, Nash Equilibrium}

\printAffiliationsAndNotice{}
\begin{abstract}
This study investigates whether sectoral capital investment allocations provide additional predictive information about changes in Canadian provincial GDP shares. Using 170 province-year observations from 2008 to 2024, we fit multinomial logistic and linear LASSO models for the direction and magnitude of share changes, respectively, and construct a non-cooperative investment game between Alberta and Ontario. Temporal cross-validation and held-out evaluation show improved predictive losses relative to historical baselines, although directional classification remains weak (40\% test accuracy). The magnitude model reduces cross-validation mean squared error by 9.41\% relative to a GDP-lags-only model. All 17 annual games satisfy the numerical convergence criterion, but weak directional discrimination limits the interpretation of the resulting strategies. These findings suggest modest predictive value for investment allocations while highlighting the limitations of model-based strategic recommendations.
\end{abstract}
\section{Introduction}
\subsection{The Question, and Why It Is Open}
National economic growth in Canada is not merely an aggregate phenomenon; it is a dynamic reallocation of economic weight across ten provinces. Because provincial shares of national Gross Domestic Product (GDP) sum to unity, capital investment decisions in one jurisdiction---such as energy extraction in Alberta versus manufacturing and services in Ontario---generate direct competitive spillovers on the relative shares of other provinces. Using Statistics Canada GDP and sectoral capital expenditure data across all ten provinces from 2006 to 2026, this project couples categorical data analysis with game theory to answer four core questions:

1. Directional Regime Classification: How accurately can multinomial and ordinal logistic regression models classify annual provincial GDP share movements into discrete regimes (increase, stable, or decrease) using domestic and competing provinces' sectoral capital investments? 2. Conditional Magnitude Estimation: Conditional on directional regime transitions, how does capital allocation across economic sectors drive the quantitative magnitude of provincial GDP share changes? 3. Strategic Nash Equilibrium: When provincial policymakers are modeled as rational players in a non-cooperative game whose payoffs are governed by these empirical transition probabilities and expected magnitudes, what sectoral investment strategies form a Nash equilibrium between Alberta and Ontario? 4. Historical Optimality: How do these model-implied equilibrium strategies compare against the historical capital investment patterns actually pursued by Alberta and Ontario over the past two decades?

Why this question is open: Existing empirical literature on GDP forecasting predominantly models continuous, single-jurisdiction growth rates in isolation---relying on univariate autoregression or black-box machine learning---which overlooks both the discrete regime shifts of relative provincial shares and cross-provincial investment competition. Conversely, while theoretical economics offers stylized models of inter-regional fiscal and investment competition, those games rarely parameterize their payoff matrices using out-of-sample probabilistic predictions from multi-category Generalized Linear Models (GLMs). By linking categorical transition probabilities directly to equilibrium payoffs, this study tests an unexamined empirical question: whether historical provincial capital allocations in Canada reflect strategically optimal best responses or systematic deviations from Nash equilibrium.

\subsection{Background} This study grows directly out of Chapter 8 (Multinomial Response Models) of Agresti (Categorical Data Analysis, 3rd ed.) and Lectures 10--18 on Generalized Linear Models for multi-category outcomes. Classifying annual provincial GDP share changes into $J=3$ states (decrease, stable, increase) motivates two complementary GLM formulations:

 Baseline-Category Logit Models (Agresti 8.1): By designating the stable regime as the reference category, this model estimates separate slope vectors for increase and decrease transitions without imposing strict monotonicity across asymmetric economic shocks.  Cumulative Logit Models (Agresti 8.2): By exploiting the natural ordering ( decrease $<$ stable $<$ increase) under the proportional odds assumption, this formulation achieves parsimonious parameter estimation and sharper asymptotic standard errors on a twenty-year macroeconomic panel.

In both specifications, the linear predictor incorporates a province's own sectoral capital expenditures alongside competing provinces' investments, yielding calibrated response probabilities $\widehat{\pi}_j(x)$ for each directional regime.

Beyond its categorical modeling foundation, this paper builds on two primary works:

1. Maccarrone, Morelli, \& Spadaccini (2021): Benchmarks linear regression, autoregression, and machine learning approaches for macroeconomic GDP forecasting, illustrating how structured statistical predictors capture economic dynamics. We adapt this predictive framework from continuous aggregate output to discrete share-change regimes and conditional magnitudes across competing Canadian provinces. 2. Nash (1951): Proves the existence of equilibrium points in finite non-cooperative games where no player can unilaterally improve their expected payoff given the strategies of rival players. We operationalize Nash's equilibrium concept by constructing a two-player strategic game between Alberta and Ontario over sectoral capital allocation strategies, where each strategy profile's expected payoff is computed directly from our fitted categorical regime probabilities and second-stage magnitude estimates.
\subsection{Data Source}

In our project, we used two datasets from Statistics
Canada: Capital Expenditure Dataset and GDP Dataset.

\begin{enumerate}

    \item \textbf{Capital Expenditure Dataset:}

    The capital expenditure dataset is from Statistics
    Canada (Table 34-10-0035-01)
    \citep{statcan_capital}.

    We collected and organized annual data for all
    10 Canadian provinces from 2006 to 2026. This
    dataset contains capital expenditure data for
    different sectors, which are classified according
    to the North American Industry Classification
    System (NAICS). All expenditure values are
    measured in millions of Canadian dollars.

    \item \textbf{GDP Dataset:}

    We also compiled the annual GDP dataset of
    Canada's 10 provinces from 2006 to 2024
    \citep{statcan_gdp}.

    This dataset includes the Gross Domestic Product
    (GDP) calculated at market prices, with all values
    expressed in millions of Canadian dollars. We use
    this dataset to calculate the GDP share of each
    province, which serves as a basis for subsequent
    modeling.

\end{enumerate}

Additional dataset characteristics and NAICS classification are provided in Appendix~\ref{supp:move0}.
\subsection{Industry Selection}
In the original dataset, 54 sector categories include 20 main sectors and 34 more detailed industry categories. Since these 34 categories are already included in the corresponding 20 main sectors, it will lead to double counting if we use all 54 categories at the same time. Therefore, we only retain 20 main sectors for industry-level analysis and eliminate more detailed sector categories. However, we still use the total capital expenditure data in the 'All Industries' category to perform the subsequent budget consistency adjustment. This filtering method can not only avoid double counting, but also simplify the data structure and let the comparison of sectors across different provinces become clearer. After filtering, our dataset includes 4,200 observations, and the number of missing values of capital expenditure reduced from 3,367 to 538, and the missing rate reduced from 29.46\% to 12.81\%.

The data preparation assumptions are detailed in Appendix~\ref{supp:move1}.
\section{Theoretical Framework}
\subsection{Missing Data Imputation}
Imputation is a method used to replace missing values
in a dataset with estimated values. Simply deleting
observations that contain missing values can lead to
a loss of information and compromise the integrity
of time-series data \citep{hyndman2021forecasting}. In this report, we use various methods to address missing values, which include interpolation, extrapolation, and zero-value imputation. Which method we choose depends on the position of the missing values within the time series and the availability of known observations.

\subsubsection{Linear Interpolation}

Linear interpolation is a method that uses two known
observations to estimate the missing values between
them. This method assumes that there is a linear
trend between two known observations
\citep{burden2016numerical}.

Thus, for estimating the missing values which are
within the two known observations, the formula is
shown in Equation~\ref{eq:app1}.

Notation is defined in Equation~\ref{eq:app1}.

In this report, we used linear interpolation to
estimate the missing values in each province and
sector independently. Whether the missing interval
is short (no more than two consecutive years of
missing data) or long (more than two consecutive
years of missing data), we adopted linear
interpolation to estimate missing values, provided
that known observations exist on both sides of the
missing interval.

\subsubsection{Linear Extrapolation}
Linear extrapolation is a method which uses the known observations' linear trend to estimate missing values. Compared with interpolation, linear extrapolation is used to estimate the missing values at the beginning or end of the time series. Let $t_i$ represent the year of each available data point and $y_i$ represent the corresponding capital expenditure. We use linear regression to fit the trend of the available data and estimate the missing values using the following formula: Equation~\ref{eq:app2}.
The slope and intercept are estimated using the
least squares method
\citep{hyndman2021forecasting}: Equation~\ref{eq:app3}.

See Equation~\ref{eq:app4}.
In this report, we use extrapolation to estimate the missing values in each province and sector independently. For the missing values at the beginning of the time interval, we use the earliest 3 available data points to do backward extrapolation; for the missing values at the end of the time interval, we use the last three available data points to do forward extrapolation. If the number of available data points is less than three, we do not perform extrapolation. Since the capital expenditure cannot be negative, we need to impose a non-negativity constraint on the extrapolation method. If the extrapolated value is less than 0, we replace it with 0. Otherwise, we retain the original extrapolated value. Thus, the final extrapolation formula is shown in Equation~\ref{eq:app4}.

\subsubsection{Budget Consistency Adjustment}
\label{sec:budget_consistency}

Budget consistency adjustment is a proportional
adjustment method used to ensure that the sum of
sectoral capital expenditures is consistent with
the total capital expenditure reported by
Statistics Canada. In this process, we only adjust
the imputed values while keeping the original
observations unchanged.

The general idea of this method is related to
calibration, which adjusts estimates to satisfy
known totals \citep{statcan2009quality}. In this
project, we apply this idea to the imputed capital
expenditure values.

\paragraph{Step 1: Establishing the Budget Constraint}
Let $p$, $j$, and $t$ represent the province, sector, and year, respectively. Let $I_{p,j,t}$ represent the corresponding capital expenditure and $T_{p,t}$ represent the reported total capital expenditure. The capital expenditure share of each sector can be expressed as: Equation~\ref{eq:app5}.

Ideally, the sum of the capital expenditure shares of the 20 main sectors should be equal to 1: Equation~\ref{eq:app6}.

Therefore, the budget constraint can be expressed as: Equation~\ref{eq:app7}.

\paragraph{Step 2: Calculation of Total Observed Investment}
We first calculate the sum of the originally observed capital expenditures for each province and year: Equation~\ref{eq:app8}.

See Equation~\ref{eq:app8}.

\paragraph{Step 3: Calculation of the Residual Budget}
The residual budget is calculated by subtracting the total observed investment from the reported total investment: Equation~\ref{eq:app9}.

See Equation~\ref{eq:app9}.

\paragraph{Step 4: Calculation of Total Imputed Investment}
We calculate the sum of the imputed capital expenditures before the proportional adjustment: Equation~\ref{eq:app10}.

See Equation~\ref{eq:app10}.

\paragraph{Step 5: Calculation of the Proportional Adjustment Factor}
To satisfy the budget constraint, we require: Equation~\ref{eq:app11}.

Therefore, the proportional adjustment factor is calculated as: Equation~\ref{eq:app12}.

To ensure that the adjustment factor is well-defined and non-negative, the following two conditions must be satisfied: Equation~\ref{eq:app13}.

\paragraph{Step 6: Proportional Adjustment}
When both conditions are satisfied, we multiply each imputed value by the corresponding adjustment factor while keeping the original observations unchanged.
The adjusted capital expenditure can be expressed as: Equation~\ref{eq:app14}.

If the conditions are not satisfied, no proportional adjustment is performed.
This method improves budget consistency while preserving the original observations and the relative proportions among the imputed values.

Feature standardization, multinomial and linear regression, and LASSO regularization are described in Equations~\ref{eq:app15}--\ref{eq:app22}.
\subsection{Temporal Cross-Validation}
Expanding-window cross-validation preserves chronological ordering \cite{hyndman2021forecasting}. For cutoff $\tau_k$, training observations satisfy $t_i\leq\tau_k$ and validation observations satisfy $\tau_k<t_i\leq\tau_{k+1}$. For candidate set $\Lambda$, select
 (see Equation~\ref{eq:app23}).

The selected model is refitted on the complete training set before test evaluation.
 (see Figure~\ref{fig:cv}).

Definitions of the evaluation metrics are provided in Equation~\ref{eq:app24}.
\subsection{Non-Cooperative Game Theory}
A strategic-form game consists of players $\mathcal N$, feasible strategy sets $\mathcal S_i$, and payoff functions $u_i:\prod_j\mathcal S_j\to\mathbb R$ \cite{osborne1994course,nash1951noncooperative}. The best response correspondence is: Equation~\ref{eq:app25}.

A pure-strategy Nash equilibrium satisfies \cite{nash1950equilibrium}
 (see Equation~\ref{eq:app26}).

An approximate equilibrium can be defined by unilateral improvement $r_i(s)=\sup_{s_i'}u_i(s_i',s_{-i})-u_i(s_i,s_{-i})$ and the condition $\max_i r_i(s)\leq\epsilon$. Existence of a pure equilibrium in a continuous game is not guaranteed by Nash's finite-game mixed-strategy existence theorem.

\section{Methodology}
\subsection{Data Preparation}
Firstly, we use the Pandas library in Python to import the original capital expenditure dataset, and filter it into 20 major industries based on the NAICS code. Subsequently, we identified and flagged the original missing value, and sorted them by province, sector and year. We also analyze the distribution of these missing values across different provinces, sectors, and years to prepare for subsequent imputation.

\subsection{Missing Data Treatment}
We perform missing value imputation independently for each province and industry. Firstly, we use linear interpolation to fill in missing values between known observations. Then, we used linear extrapolation to fill in missing values at the beginning and end of the time series. Finally, we replaced the 21 completely missing observations in the PEI mining industry with 0. Table~\ref{tab:app1} summarized the results of each missing value imputation method: Table~\ref{tab:app1}.

After the above process, all 538 missing capital expenditure values have been filled, reducing the missing rate from 12.81\% to 0\%. We then perform the budget consistency adjustment on the filled data.

\subsection{Budget Consistency Adjustment}
After completing the imputation of missing values, we extracted the total capital expenditure for the "All Industries" category from the original dataset, and combined it with the imputed dataset by province and year. Subsequently, we applied the method described in
Section~\ref{sec:budget_consistency} to calculate
proportional adjustment factors. Where the specified
adjustment criteria were met, the imputed values
were adjusted proportionally, while the original
observed values remained unchanged. Of the 538 imputed values, 516 were subject to adjustment. Following these adjustments, the mean absolute budget error decreased from 0.987\% to approximately 0.0005\%, indicating a significant improvement in budget consistency. (see Table~\ref{tab:app2}).

 (see Figure~\ref{fig:app3}).
Figure~\ref{fig:app3} shows that the mean absolute budget error of all provinces are approached to 0 after adjustment. PEI had the largest mean absolute budget error before adjustment. The results demonstrate that the proportional adjustment method effectively improves budget consistency.

\subsection{Final Cleaned Dataset}
Following industry filtering, the imputation of missing values, and adjustments to ensure budgetary consistency, the final cleaned capital expenditure dataset contains 4200 observations, covering 20 major industries across 10 Canadian provinces from 2006 to 2026. All missing values for capital expenditures have been imputed, and the sum of capital expenditures across individual industries is broadly consistent with the reported total capital expenditure. This dataset will be used for subsequent statistical modeling. (see Table~\ref{tab:app3}).

\subsection{Predictive Model Specification}
Let $s_{p,t}$ denote the provincial GDP share expressed as a fraction. The annual change in percentage points and its magnitude are
 (see Equation~\ref{eq:app27}).

The adjusted sectoral investments and reported total budgets define own and external shares: Equation~\ref{eq:app28}.

The predictor vector combines these shares with lagged GDP information: Equation~\ref{eq:app29}.

Merging the datasets by province and year and excluding the first two years to accommodate the lagged features yields 170 province-year observations from 2008 to 2024. Investment predictors are contemporaneous with the response year; the analysis therefore evaluates conditional prediction rather than a strictly ex ante forecast.
\subsubsection{Direction Model}
With $\epsilon=0.05$ percentage points, define
 (see Equation~\ref{eq:app30}).

For each category $k$, the multinomial logistic LASSO uses standardized predictors $\mathbf z_{p,t}$: Equation~\ref{eq:app31}.

The penalized objective is the negative log-likelihood plus an $L_1$ penalty on the slopes. Stable is used as the reference for odds-ratio interpretation, not as a constraint on the fitted symmetric softmax coefficients. For a one-standard-deviation increase in predictor $r$, the odds ratio is $\exp(\widehat\beta_{r,k}-\widehat\beta_{r,Stable})$.
\subsubsection{Magnitude Model}
The linear LASSO estimates the unconditional absolute change using the same predictors: Equation~\ref{eq:app32}.

The fitting objective is $(2n)^{-1}\sum_i(m_i-\beta_0-\mathbf z_i^\top\boldsymbol\beta)^2+\alpha\sum_r|\beta_r|$.
\subsection{Model Training and Regularization}
The training period is 2008--2020 (130 observations), and the held-out test period is 2021--2024 (40 observations). Three expanding-window folds are used for both models, keeping all provinces of a year together.
 (see Table~\ref{tab:app4}).

Within each fold, StandardScaler estimates the mean and denominator-$n$ standard deviation exclusively from the fold's training observations; a constant feature receives scale one. The same transformation is applied to validation observations. GridSearchCV selects the candidate minimizing the equally weighted mean of the three validation losses. The direction grid is $C_m=10^{-4+7m/49}$ and the magnitude grid is $\alpha_m=10^{-6+7m/49}$, for $m=0,\ldots,49$. Smaller $C$ implies stronger regularization, whereas larger $\alpha$ implies stronger regularization.
 (see Equation~\ref{eq:app33}).

Both pipelines are refitted on the complete training period at their selected parameters and evaluated on the held-out years. Fold-specific scaling does not eliminate the potential leakage introduced by earlier full-period imputation.
\subsection{Predictive Performance Evaluation}
The direction model is compared with uniform probabilities and historical class frequencies estimated from each training subset. The magnitude model is compared with the historical mean and, in cross-validation, an ordinary linear regression using only the two lagged GDP features. The latter comparison assesses incremental predictive information from investment variables under the evaluated specifications. Test magnitude performance is compared with the historical mean. Direction performance is evaluated using log loss, accuracy, a confusion matrix and quadratic weighted kappa with category order Decrease, Stable, Increase. Magnitude performance is evaluated using MSE, RMSE and relative skill. A feature is selected when at least one of its fitted slopes is nonzero.
\subsection{Game-Theoretic Implementation}
\subsubsection{Players and Feasible Strategies}
For each year $t$, define a static game with players $\mathcal N=\{AB,ON\}$. The remaining eight provinces retain their observed investments. Each player has a fixed reported budget $B_{p,t}$ and chooses a vector of 20 sectoral shares. Historical bounds are estimated only from the training years $\mathcal T$: Equation~\ref{eq:app34}.

 (see Equation~\ref{eq:app35}).

Feasibility requires nonnegative ordered bounds and $\sum_j L_{p,j}\leq1\leq\sum_jH_{p,j}$. A feasible starting point is
 (see Equation~\ref{eq:app36}).

\subsubsection{Strategic Dependence and Payoffs}
Let $R_{j,t}$ be the fixed sectoral investment of the remaining eight provinces and $B_{R,t}$ their total reported budget. The external predictors become
 (see Equation~\ref{eq:app37}).

Each player's own predictors equal its chosen shares; lagged GDP features remain fixed. The fitted training scalers transform these strategy-dependent vectors. \\Let $\widehat m^+_{p,t}=\max\{0,\widehat m_{p,t}\}$ and let $\widehat\pi^k_{p,t}$ denote the fitted trend probabilities. Assign representative outcomes $+\widehat m^+$, zero and $-\widehat m^+$ to Increase, Stable and Decrease, respectively. The resulting payoff is: Equation~\ref{eq:app38}.

This is a model-based proxy, not an exact conditional expectation: the magnitude model is unconditional and stable changes need not be zero.
\subsubsection{Best Responses and Numerical Equilibrium Algorithm}
For fixed opponent strategy, the best response solves $\max_{\mathbf w_p\in\mathcal S_p}U_{p,t}$. The implementation minimizes the negative payoff using SLSQP, with 1000 maximum inner iterations and objective tolerance $10^{-12}$. Each call starts at the feasible allocation defined above. Solver success and feasibility are checked using tolerance $10^{-8}$. Define $\widetilde{BR}_p$ as the numerical best response returned by SLSQP. At a candidate profile $\mathbf w$, the estimated unilateral improvement is
 (see Equation~\ref{eq:app39}).

The iterative best-response pseudocode is provided in Appendix~\ref{supp:move8}.
The procedure is repeated independently for 2008--2024 using the same fitted models and strategy bounds, but year-specific budgets, external investments and GDP lags. The local optimization gaps are not certified global regret bounds.
 (see Figure~\ref{fig:app4}).

\subsubsection{Historical Comparison}
For each player and year, compute $\Delta U_{p,t}=U_{p,t}(\mathbf w^*)-U_{p,t}(\mathbf w^{Hist})$ and sectoral differences $100(w^*_{p,j,t}-w^{Hist}_{p,j,t})$. Historical allocations may lie outside the training-derived bounds. These comparisons are retrospective model-based scenarios, not causal estimates or independently fitted annual forecasts.\\

\section{Results}
\subsection{Direction Model}
The selected inverse regularization strength was $C^*=0.0719686$. Five of 42 features were retained: own agriculture, arts and public administration, external educational services, and lagged GDP share.
 (see Table~\ref{tab:app5}).
\begin{table}[t]\centering\caption{Direction model log loss}\begin{tabular}{lrr}\toprule Model&CV&Test\\\midrule Uniform&1.098612&1.098612\\Historical frequencies&1.118133&1.106674\\Multinomial LASSO&1.074500&0.999882\\\bottomrule\end{tabular}\label{tab:app5}\end{table}

\begin{figure}[t]\centering\includegraphics[width=.85\linewidth]{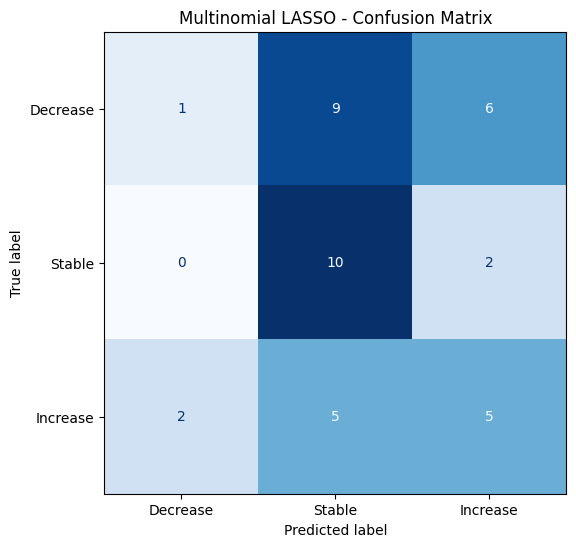}\caption{Held-out confusion matrix from the final notebook.}\label{fig:app5}\end{figure}

Test accuracy was 40\%, compared with 30\% for the historical-frequency classifier. Quadratically weighted kappa was $-0.0435$, with eight errors between opposite directional categories. Thus, improved probability estimates did not translate into strong ordinal classification.
 (see Figure~\ref{fig:app5}).

\subsection{Odds Ratio Analysis}

The Multinomial LASSO model retained 5 out of 42
explanatory variables, representing a feature
reduction of 88.10\%.

Figure~\ref{fig:odds_ratios} presents the estimated
odds ratios for the selected explanatory variables
across the three pairwise category comparisons.

 (see Figure~\ref{fig:odds_ratios}).

The odds ratio analysis reveals three main patterns.

First, own investment shares in agriculture,
arts and entertainment, and public administration
are associated with greater stability in provincial
GDP shares, without favoring a particular direction
of change.

Second, external investment in educational services
exhibits a small positive association with increases
relative to decreases, with an estimated odds ratio
of 1.0235.

Finally, the previous year's GDP share exhibits
the largest estimated odds ratio. A one-standard-
deviation increase in this variable is associated
with approximately 70.77\% higher odds of either
an increase or a decrease relative to stability,
holding the remaining explanatory variables constant.\\

\subsection{Magnitude Model}
The selected penalty was $\alpha^*=0.1$. Six of 42 predictors were retained (85.71\% reduction): own mining, external accommodation and food services, health care, retail trade and utilities, and lagged GDP share. The latter had the largest standardized coefficient (0.142286).
 (see Table~\ref{tab:app6}).
\begin{table}[t]\centering\caption{Magnitude model cross-validation performance}\begin{tabular}{lrr}\toprule Model&MSE&RMSE\\\midrule Historical mean&0.189133&0.434894\\GDP lags only&0.164054&0.405035\\Full LASSO&0.148620&0.385512\\\bottomrule\end{tabular}\label{tab:app6}\end{table}

The full model reduced CV MSE by 9.41\% relative to the GDP-lags-only model. Test MSE and RMSE were 0.123476 and 0.351391, compared with 0.183783 and 0.428699 for the historical mean. Test MSE skill was 32.81\%. No held-out comparison with the GDP-lags-only model was reported.
 (see Figure~\ref{fig:app7}).

\subsection{Annual Numerical Equilibria}
All 17 annual games satisfied the numerical convergence criterion after one iteration. The largest estimated gap was $2.21\times10^{-17}$, below the tolerance $10^{-6}$. This does not establish global equilibrium or uniqueness.
 (see Table~\ref{tab:app7}).
\begin{table}[t]\centering\caption{Comparison with historical estimated payoffs}\small\setlength{\tabcolsep}{3pt}\begin{tabular}{lrr}\toprule &Alberta&Ontario\\\midrule Years with higher payoff&7/17&2/17\\Mean payoff difference&$-0.000435$&$-0.003152$\\Test years with higher payoff&4/4&0/4\\\bottomrule\end{tabular}\label{tab:app7}\end{table}

 (see Figure~\ref{fig:app8}).

 (see Figure~\ref{fig:app9}).

\section{Discussion}
The magnitude comparison provides evidence of incremental predictive information in temporal validation, but the direction model was not compared with a GDP-lags-only classifier. The numerical game illustrates strategic interaction under fitted payoffs rather than policy optimality. The one-iteration convergence may reflect weak strategic sensitivity or local optimization; it does not establish uniqueness.

\subsection{Economic Interpretation and Potential
Investment Recommendations}

The odds ratio analysis presented in
Figure~\ref{fig:odds_ratios} illustrates how the
proposed statistical framework could potentially
support provincial investment decisions.

For instance, a province seeking to maintain a
stable GDP share could investigate investment
allocations toward agriculture, arts and
entertainment, and public administration.

A one-standard-deviation increase in the investment
share of these sectors is associated with a
reduction of approximately 10.50\%, 14.37\%,
and 16.11\%, respectively, in the estimated odds
of either increasing or decreasing GDP share
relative to stability.

However, none of these sectors exhibits a
directional preference between increasing and
decreasing GDP share.

This finding is particularly relevant to the
proposed payoff function, since its value depends
on the difference between the estimated
probabilities of these two outcomes.

Consequently, explanatory variables that primarily
distinguish stability from change may provide
limited information for identifying investment
strategies that maximize provincial GDP share.

With improved predictive models, odds ratio
analysis could serve as a preliminary tool for
identifying potentially favorable investment
sectors, while the game-theoretic framework
could determine how to distribute the available
capital across sectors under budgetary and
competitive constraints.

Nevertheless, given the limited predictive
performance of the current model and the
observational nature of the data, these findings
should be interpreted as exploratory associations
rather than validated investment recommendations.

\section{Limitations and Future Research Directions}

The imputation procedure assumes temporal continuity
in provincial sectoral capital expenditures, which may
not accurately reflect actual investments during long
missing intervals or sudden economic changes.
Furthermore, imputation before splitting the dataset
may introduce data leakage \citep{sklearn_pitfalls}.
Future research should integrate imputation into the
temporal validation framework.

The limited number of historical observations restricts
predictive performance. Longer historical series,
higher-frequency observations, additional economic
indicators, and alternative predictive methods could
be explored. Hierarchical models could also account
for provincial heterogeneity while sharing statistical
information across provinces.

Improving directional discrimination and incorporating
predictive uncertainty should be priorities in future
research. Additionally, estimating category-specific
conditional magnitudes could provide a more flexible
payoff function (Equation~\ref{eq:app42}) that accounts
for asymmetric economic changes.

The game-theoretic framework considers only Alberta
and Ontario. Future research could incorporate all ten
provinces, investigate alternative optimization
algorithms, and conduct sensitivity analyses.
Numerical convergence does not guarantee global
optimality or equilibrium uniqueness. Furthermore,
causal validation would be necessary before using
the framework as an economic decision-support tool.
\section{Conclusions}

This study developed an integrated statistical
and game-theoretic framework to investigate
whether sectoral capital investment allocations
provide additional predictive information about
changes in Canadian provincial GDP shares.

By combining Multinomial Logistic LASSO and
Linear LASSO models, the proposed methodology
estimates both the direction and magnitude of
provincial GDP share changes while incorporating
domestic investment allocations, competing
provinces' investment allocations, and historical
GDP information.

The empirical results suggest that sectoral
investment allocations contain some predictive
information regarding the magnitude of GDP share
changes. However, the classification model
exhibited limited ability to distinguish between
increasing and decreasing outcomes.

This limitation has important implications for
the game-theoretic framework, since the proposed
payoff function depends directly on the difference
between the estimated probabilities of increasing
and decreasing GDP share.

When these probabilities are similar, their
contributions tend to cancel each other, reducing
the magnitude of the estimated payoffs and limiting
the ability of the optimization algorithm to
identify strategically advantageous investment
allocations.

Despite these limitations, the proposed methodology
provides a structured framework for connecting
statistical prediction with strategic economic
decision-making.

Rather than exclusively predicting future economic
outcomes, the framework allows alternative
investment allocations to be evaluated while
accounting for the investment decisions of competing
provinces and maintaining budgetary feasibility.

With sufficiently accurate and reliable predictive
models, this approach could potentially serve as
a decision-support tool for provincial policymakers.

In particular, it could assist provinces in
evaluating how their available capital investment
budgets might be distributed across economic
sectors to improve their expected economic
performance under different competitive scenarios.

Such a framework could also be used to investigate
how changes in the investment strategies of one
province may influence the preferred investment
allocations of other provinces.

However, the current empirical results do not
provide sufficient evidence to recommend specific
investment reallocations as economically optimal
policies.

The main contribution of this study is therefore
the development of an exploratory and extensible
methodological framework rather than the
identification of definitive optimal investment
strategies.

The practical usefulness of this framework depends
fundamentally on improving the predictive accuracy,
reliability, and economic validity of its underlying
statistical models.

\nocite{*}
\bibliographystyle{icml2027}
\bibliography{references}

\begin{thebibliography}{22}
\providecommand{\natexlab}[1]{#1}
\providecommand{\url}[1]{\texttt{#1}}
\expandafter\ifx\csname urlstyle\endcsname\relax
  \providecommand{\doi}[1]{doi: #1}\else
  \providecommand{\doi}{doi: \begingroup \urlstyle{rm}\Url}\fi

\bibitem[Agresti(2013)]{agresti2013categorical}
Agresti, A.
\newblock \emph{Categorical Data Analysis}.
\newblock Wiley, 3 edition, 2013.

\bibitem[Burden et~al.(2016)Burden, Faires, and Burden]{burden2016numerical}
Burden, R.~L., Faires, J.~D., and Burden, A.~M.
\newblock \emph{Numerical Analysis}.
\newblock Cengage Learning, 10 edition, 2016.
\newblock URL \url{https://books.google.com/books?vid=ISBN9781305253667}.

\bibitem[Cohen(1968)]{cohen1968weighted}
Cohen, J.
\newblock Weighted kappa: Nominal scale agreement with provision for scaled disagreement or partial credit.
\newblock \emph{Psychological Bulletin}, 70\penalty0 (4):\penalty0 213--220, 1968.
\newblock \doi{10.1037/h0026256}.

\bibitem[Friedman et~al.(2010)Friedman, Hastie, and Tibshirani]{friedman2010regularization}
Friedman, J., Hastie, T., and Tibshirani, R.
\newblock Regularization paths for generalized linear models via coordinate descent.
\newblock \emph{Journal of Statistical Software}, 33\penalty0 (1):\penalty0 1--22, 2010.
\newblock \doi{10.18637/jss.v033.i01}.

\bibitem[Gneiting \& Raftery(2007)Gneiting and Raftery]{gneiting2007strictly}
Gneiting, T. and Raftery, A.~E.
\newblock Strictly proper scoring rules, prediction, and estimation.
\newblock \emph{Journal of the American Statistical Association}, 102\penalty0 (477):\penalty0 359--378, 2007.
\newblock \doi{10.1198/016214506000001437}.

\bibitem[{Government of Canada}(n.d.)]{governmentcanada_mining}
{Government of Canada}.
\newblock Sector profile -- mining, quarrying, and oil and gas extraction: Atlantic region 2024, n.d.
\newblock URL \url{https://www.jobbank.gc.ca/trend-analysis/job-market-reports/atlantic-region/sectoral-profile-mining}.

\bibitem[Hastie et~al.(2009)Hastie, Tibshirani, and Friedman]{hastie2009elements}
Hastie, T., Tibshirani, R., and Friedman, J.
\newblock \emph{The Elements of Statistical Learning: Data Mining, Inference, and Prediction}.
\newblock Springer, 2 edition, 2009.
\newblock \doi{10.1007/978-0-387-84858-7}.

\bibitem[Hyndman \& Athanasopoulos(2021)Hyndman and Athanasopoulos]{hyndman2021forecasting}
Hyndman, R.~J. and Athanasopoulos, G.
\newblock \emph{Forecasting: Principles and Practice}.
\newblock OTexts, 3 edition, 2021.
\newblock URL \url{https://otexts.com/fpp3/}.

\bibitem[Kraft(1988)]{kraft1988slsqp}
Kraft, D.
\newblock A software package for sequential quadratic programming.
\newblock In \emph{DFVLR-FB 88-28}. Deutsche Forschungs- und Versuchsanstalt fuer Luft- und Raumfahrt, 1988.

\bibitem[Maccarrone et~al.(2021)Maccarrone, Morelli, and Spadaccini]{maccarrone2021gdp}
Maccarrone, G., Morelli, G., and Spadaccini, S.
\newblock {GDP} forecasting: Machine learning, linear or autoregression?
\newblock \emph{Frontiers in Artificial Intelligence}, 4:\penalty0 757864, 2021.
\newblock \doi{10.3389/frai.2021.757864}.

\bibitem[Murphy(1988)]{murphy1988skill}
Murphy, A.~H.
\newblock Skill scores based on the mean square error and their relationships to the correlation coefficient.
\newblock \emph{Monthly Weather Review}, 116\penalty0 (12):\penalty0 2417--2424, 1988.

\bibitem[Nash(1951)]{nash1951noncooperative}
Nash, J.
\newblock Non-cooperative games.
\newblock \emph{Annals of Mathematics}, 54\penalty0 (2):\penalty0 286--295, 1951.
\newblock \doi{10.2307/1969529}.

\bibitem[Nash(1950)]{nash1950equilibrium}
Nash, J.~F.
\newblock Equilibrium points in n-person games.
\newblock \emph{Proceedings of the National Academy of Sciences}, 36\penalty0 (1):\penalty0 48--49, 1950.
\newblock \doi{10.1073/pnas.36.1.48}.

\bibitem[Osborne \& Rubinstein(1994)Osborne and Rubinstein]{osborne1994course}
Osborne, M.~J. and Rubinstein, A.
\newblock \emph{A Course in Game Theory}.
\newblock MIT Press, 1994.

\bibitem[Pedregosa et~al.(2011)Pedregosa, Varoquaux, Gramfort, Michel, Thirion, Grisel, Blondel, Prettenhofer, Weiss, Dubourg, Vanderplas, Passos, Cournapeau, Brucher, Perrot, and Duchesnay]{pedregosa2011scikit}
Pedregosa, F., Varoquaux, G., Gramfort, A., Michel, V., Thirion, B., Grisel, O., Blondel, M., Prettenhofer, P., Weiss, R., Dubourg, V., Vanderplas, J., Passos, A., Cournapeau, D., Brucher, M., Perrot, M., and Duchesnay, E.
\newblock Scikit-learn: Machine learning in python.
\newblock \emph{Journal of Machine Learning Research}, 12:\penalty0 2825--2830, 2011.

\bibitem[{Scikit-learn developers}(n.d.)]{sklearn_pitfalls}
{Scikit-learn developers}.
\newblock Common pitfalls and recommended practices, n.d.
\newblock URL \url{https://scikit-learn.org/stable/common_pitfalls.html}.

\bibitem[{Statistics Canada}(2009)]{statcan2009quality}
{Statistics Canada}.
\newblock \emph{Statistics Canada Quality Guidelines}, 5 edition, 2009.
\newblock URL \url{https://www150.statcan.gc.ca/n1/pub/12-539-x/12-539-x2009001-eng.htm}.
\newblock Catalogue No. 12-539-X.

\bibitem[{Statistics Canada}(2022)]{statcan2022naics}
{Statistics Canada}.
\newblock North american industry classification system ({NAICS}) canada 2022 version 1.0, 2022.
\newblock URL \url{https://www.statcan.gc.ca/en/subjects/standard/naics/2022/v1/introduction}.

\bibitem[{Statistics Canada}(n.d.{\natexlab{a}})]{statcan_capital}
{Statistics Canada}.
\newblock Capital and repair expenditures, non-residential tangible assets, by industry and geography, n.d.{\natexlab{a}}.
\newblock URL \url{https://doi.org/10.25318/3410003501-eng}.
\newblock Table 34-10-0035-01.

\bibitem[{Statistics Canada}(n.d.{\natexlab{b}})]{statcan_gdp}
{Statistics Canada}.
\newblock Gross domestic product, income-based, provincial and territorial, annual, n.d.{\natexlab{b}}.
\newblock URL \url{https://doi.org/10.25318/3610022101-eng}.
\newblock Table 36-10-0221-01.

\bibitem[Tibshirani(1996)]{tibshirani1996regression}
Tibshirani, R.
\newblock Regression shrinkage and selection via the lasso.
\newblock \emph{Journal of the Royal Statistical Society: Series B (Methodological)}, 58\penalty0 (1):\penalty0 267--288, 1996.
\newblock \doi{10.1111/j.2517-6161.1996.tb02080.x}.

\bibitem[Virtanen et~al.(2020)]{virtanen2020scipy}
Virtanen, P. et~al.
\newblock {SciPy} 1.0: Fundamental algorithms for scientific computing in python.
\newblock \emph{Nature Methods}, 17:\penalty0 261--272, 2020.
\newblock \doi{10.1038/s41592-019-0686-2}.

\end{thebibliography}
\clearpage
\appendix
\onecolumn
\numberwithin{equation}{section}
\numberwithin{figure}{section}
\numberwithin{table}{section}
\section{Supplementary Details and Algorithm}
\subsection{Dataset description and NAICS classification}\label{supp:move0}
\paragraph{Dataset Introduction}
1. Capital Expenditure Dataset: The original dataset contains 11,430 observations and 5 variables, which cover 10 Canadian provinces, 54 sectors and 1 aggregate category for all sectors. The time period is from 2006 to 2026. Each record includes the capital expenditure and data status flag in a specific year for a certain province and a certain sector. In the dataset, the 5 variables represent year, province, sector, capital expenditure, and data status, respectively. Among them, year and capital expenditure are numerical variables, and province, sector and data status are categorical variables. Furthermore, there are 3,367 missing values of capital expenditure, which account for about 29.46\% of all observations. 2. GDP Dataset: This dataset contains 190 observations and 18 variables, which covered Canada's 10 provinces from 2006 to 2024. However, since this project only required data only related to GDP, we have retained 4 variables: province, year, GDP, and GDP share. Among these, Year, GDP, and GDP share are numerical variables, while Province is a categorical variable. Furthermore, there are no missing value within these 4 variables, so no additional missing value imputation is needed.

\paragraph{NAICS Classification}

NAICS is an industry classification system jointly
developed by Canada, the United States, and Mexico,
and it is used to classify businesses based on their
economic activities.

This system adopts a hierarchical classification
structure, where two-digit codes represent main
sectors and codes with more than two digits represent
more detailed industry categories.

\begin{figure}[H]\centering\includegraphics[width=.78\linewidth]{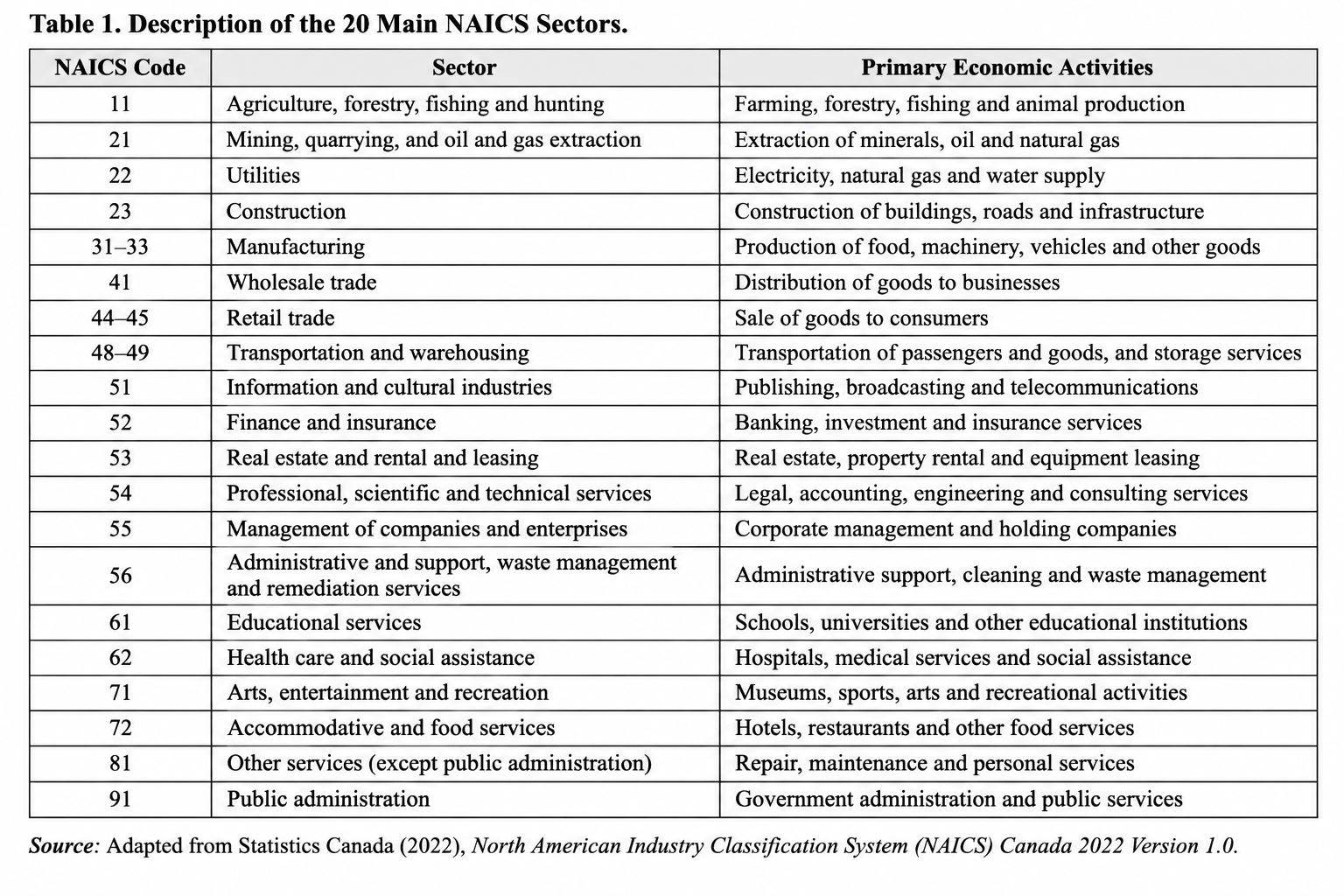}\caption{NAICS main sectors.}\label{fig:app1}\end{figure}

According to \citet{statcan2022naics}, NAICS divides
the economy into 20 main sectors. Figure~\ref{fig:app1}
shows these 20 sectors and their primary economic
activities.

 (see Figure~\ref{fig:app1}).

\subsection{Data assumptions}\label{supp:move1}
\paragraph{Assumptions}
\paragraph{Interpolation and Extrapolation Assumptions}
When addressing missing values, we assume that the capital expenditure from the same sector and the same province has some continuity. Thus, we assume interpolation can reasonably estimate missing values which are between known observations. Furthermore, we also assume extrapolation can be based on the known trend of observations to estimate the missing values which are outside the observed range.

However, these estimated values may not fully reflect the actual capital expenditures, especially in situations where some sudden economic changes occur.

\paragraph{Zero-Value Assumption}

In the original dataset, the capital expenditure data
for sector 21 (Mining, Quarrying, and Oil and Gas
Extraction) in Prince Edward Island (PEI) from 2006
to 2026 are completely missing. Since we do not have
any known observations, we cannot use interpolation
or extrapolation to estimate any missing data.

According to the Job Bank industry report, this sector
only contributed about \$3.5 million to PEI's real GDP
in 2024, which accounted for about 0.046\% of the real
GDP of PEI \citep{governmentcanada_mining}. Considering
that this sector has a very small proportion in the
local economy, we assume that its capital expenditure
is approximately 0, and replace all 21 missing values
with 0.

However, a low GDP share does not necessarily mean
low capital expenditure. Therefore, this assumption
may underestimate the actual capital expenditure.

\paragraph{Budget Consistency Assumption}
We assume that, in the same province and the same year, the sum of the capital expenditure of 20 predominant sectors should be equal to the total capital expenditure reported by Statistics Canada. However, since we estimated the missing values of every province and sector independently, the sum of capital expenditure after imputation may not satisfy this constraint. To ensure this constraint is satisfied, while keeping the original observations unchanged, we apply a proportional adjustment to the imputed values.

\subsection{Iterative best-response algorithm}\label{supp:move8}
\begin{quote}\textbf{Algorithm 1: Iterative best response for year $t$}\par
Initialize both players at $\mathbf w_p^{(0)}$. Set $\delta=10^{-6}$.\par
For $r=0,\ldots,99$:\par
\quad 1. Update $\mathbf w_{AB}^{(r+1)}=\widetilde{BR}_{AB}(\mathbf w_{ON}^{(r)})$.\par
\quad 2. Update $\mathbf w_{ON}^{(r+1)}=\widetilde{BR}_{ON}(\mathbf w_{AB}^{(r+1)})$.\par
\quad 3. Recompute both numerical best responses at the updated profile.\par
\quad 4. Abort if any optimization fails or returns an infeasible strategy.\par
\quad 5. Calculate both estimated gaps; if $\max_p\widehat r_p\leq\delta$, return the profile as numerically converged.\par
If the iteration limit is reached, report nonconvergence.
\end{quote}
\clearpage
\section{Mathematical Formulas}
\subsection*{Theoretical Framework -- Linear Interpolation}
\begin{equation}
    \hat{y}_t =
    y_1 +
    \frac{y_2-y_1}{t_2-t_1}(t-t_1),
    \qquad t_1<t<t_2.
\label{eq:app1}\end{equation}

Let $t_1$ and $t_2$ be the years corresponding to
the two known observations, respectively, and let
$y_1$ and $y_2$ be the corresponding capital
expenditures of those two known observations.

where $t$ represents the year of the missing value
and $\hat{y}_t$ represents the estimated capital
expenditure in year $t$.

\subsection*{Theoretical Framework -- Linear Extrapolation}
\begin{equation}\hat y_t=\hat\beta_0+\hat\beta_1t\label{eq:app2}\end{equation}
\begin{equation}\begin{aligned}
\hat\beta_1 &= \frac{\sum_{i=1}^{3}(t_i-\bar t)(y_i-\bar y)}{\sum_{i=1}^{3}(t_i-\bar t)^2},\\
\hat\beta_0 &= \bar y-\hat\beta_1\bar t.
\end{aligned}\label{eq:app3}\end{equation}
\begin{equation}\hat y_t=\max\{0,\hat\beta_0+\hat\beta_1t\}\label{eq:app4}\end{equation}

where:
\begin{itemize}
\item $t_i$: the year of each data point used to fit the linear regression
\item $y_i$: the capital expenditure in the corresponding year
\item $\bar t$: the mean of the three years
\item $\bar y$: the mean of the three capital expenditure values
\item $\hat\beta_0$: the estimated intercept
\item $\hat\beta_1$: the estimated slope
\item $t$: the year of the missing value
\item $\hat y_t$: the estimated capital expenditure in year $t$
\end{itemize}

\subsection*{Theoretical Framework -- Budget Consistency Adjustment}
\begin{equation}
w_{p,j,t}=\frac{I_{p,j,t}}{T_{p,t}}
\label{eq:app5}\end{equation}
\begin{equation}
\sum_{j=1}^{20}w_{p,j,t}=1
\label{eq:app6}\end{equation}
\begin{equation}
\sum_{j=1}^{20}I_{p,j,t}=T_{p,t}
\label{eq:app7}\end{equation}
\begin{equation}
S_{p,t}^{Obs}=\sum_{j\in O_{p,t}} I_{p,j,t}
\label{eq:app8}\end{equation}

where $O_{p,t}$ represents the set of sectors with originally observed values.

\begin{equation}
R_{p,t}=T_{p,t}-S_{p,t}^{Obs}
\label{eq:app9}\end{equation}

where $R_{p,t}$ represents the remaining budget available for the originally missing sectors.

\begin{equation}
S_{p,t}^{Imp}=\sum_{j\in M_{p,t}}\hat I_{p,j,t}
\label{eq:app10}\end{equation}

where:
\begin{itemize}
\item $M_{p,t}$: the set of sectors with originally missing values.
\item $\hat I_{p,j,t}$: the imputed capital expenditure before adjustment.
\end{itemize}

\begin{equation}
k_{p,t}S_{p,t}^{Imp}=R_{p,t}
\label{eq:app11}\end{equation}
\begin{equation}
k_{p,t}=\frac{R_{p,t}}{S_{p,t}^{Imp}}
\label{eq:app12}\end{equation}
\begin{equation}
R_{p,t}\geq 0,\qquad S_{p,t}^{Imp}>0
\label{eq:app13}\end{equation}
\begin{equation}
\tilde I_{p,j,t}=\begin{cases}
I_{p,j,t}, & j\in O_{p,t},\\
k_{p,t}\hat I_{p,j,t}, & j\in M_{p,t}.
\end{cases}
\label{eq:app14}\end{equation}
\subsection*{Theoretical Framework -- Feature Standardization}
\begin{equation}\bar x_j=\frac1n\sum_{i=1}^n x_{ij},\qquad s_j=\sqrt{\frac1n\sum_{i=1}^n(x_{ij}-\bar x_j)^2},\qquad z_{ij}=\frac{x_{ij}-\bar x_j}{s_j}.\label{eq:app15}\end{equation}

\paragraph{Feature Standardization}
Feature standardization transforms predictors to a common scale, which is particularly relevant when regression coefficients are penalized \cite{hastie2009elements}. For predictor $j$, define
 (see Equation~\ref{eq:app15}).

For nonconstant predictors, this transformation yields zero mean and unit variance under the denominator-$n$ convention. Scaling parameters should be estimated from the training subset and applied unchanged to validation and test observations.

\subsection*{Theoretical Framework -- Multinomial Logistic Regression}
\begin{equation}\pi_{ik}=\frac{\exp(\eta_{ik})}{\sum_{h=1}^K\exp(\eta_{ih})},\qquad \sum_{k=1}^K\pi_{ik}=1.\label{eq:app16}\end{equation}
\begin{equation}\log(\pi_{ik}/\pi_{ir})=\beta_{0k}-\beta_{0r}+\mathbf{x}_i^\top(\boldsymbol\beta_k-\boldsymbol\beta_r).\label{eq:app17}\end{equation}
\begin{equation}\ell(\Theta)=\sum_{i=1}^n\sum_{k=1}^K\mathbb I(Y_i=k)\log\pi_{ik}.\label{eq:app18}\end{equation}

\paragraph{Multinomial Logistic Regression}
Multinomial logistic regression models a categorical response with $K$ mutually exclusive outcomes \cite{agresti2013categorical}. For predictor vector $\mathbf{x}_i$, define $\eta_{ik}=\beta_{0k}+\mathbf{x}_i^\top\boldsymbol\beta_k$. The conditional probabilities are
 (see Equation~\ref{eq:app16}).

Relative to reference category $r$, the log odds are
 (see Equation~\ref{eq:app17}).

Under conditional independence, the log-likelihood is
 (see Equation~\ref{eq:app18}).

Maximum likelihood estimation maximizes this expression, and the predicted category is $\widehat Y_i=\arg\max_k\widehat\pi_{ik}$.

\subsection*{Theoretical Framework -- Linear Regression}
\begin{equation}Y_i=\beta_0+\mathbf{x}_i^\top\boldsymbol\beta+\varepsilon_i,\qquad E(\varepsilon_i\mid\mathbf{x}_i)=0.\label{eq:app19}\end{equation}

\paragraph{Linear Regression}
Multiple linear regression describes a continuous response through \cite{hastie2009elements}
 (see Equation~\ref{eq:app19}).

Ordinary least squares minimizes $\sum_i(y_i-\beta_0-\mathbf{x}_i^\top\boldsymbol\beta)^2$. With a design matrix $X$ including the intercept and having full column rank, the solution is $(X^\top X)^{-1}X^\top\mathbf y$. Strong dependencies among predictors may make estimates unstable or nonunique.

\subsection*{Theoretical Framework -- LASSO Regularization}
\begin{equation}\widehat{\boldsymbol\beta}_\lambda=\arg\min_{\boldsymbol\beta}\{\mathcal L(\boldsymbol\beta)+\lambda\sum_j|\beta_j|\}.\label{eq:app20}\end{equation}
\subsection*{Theoretical Framework -- Multinomial LASSO}
\begin{equation}\min_\Theta\left\{-\frac1n\sum_{i,k}\mathbb I(Y_i=k)\log\pi_{ik}+\lambda\sum_{k,j}|\beta_{jk}|\right\}.\label{eq:app21}\end{equation}
\subsection*{Theoretical Framework -- Linear LASSO}
\begin{equation}\min_{\beta_0,\boldsymbol\beta}\left\{\frac1{2n}\sum_i(y_i-\beta_0-\mathbf{x}_i^\top\boldsymbol\beta)^2+\lambda\sum_j|\beta_j|\right\}.\label{eq:app22}\end{equation}

\paragraph{LASSO Regularization}
The Least Absolute Shrinkage and Selection Operator (LASSO) adds an $L_1$ penalty to the estimation objective, allowing coefficients to shrink exactly to zero \cite{tibshirani1996regression}.
 (see Equation~\ref{eq:app20}).

The intercept is generally unpenalized. Increasing $\lambda$ strengthens shrinkage.
\paragraph{Multinomial LASSO}
For multinomial regression, the penalized objective can be written as \cite{friedman2010regularization}
 (see Equation~\ref{eq:app21}).

\paragraph{Linear LASSO}
For a continuous response, the corresponding objective is
 (see Equation~\ref{eq:app22}).

If all slopes are zero, the fitted model reduces to the training response mean.

\subsection*{Theoretical Framework -- Temporal Cross-Validation}
\begin{equation}CV(\lambda)=\frac1K\sum_{k=1}^K\mathcal L_k(\lambda),\qquad \lambda^*=\arg\min_{\lambda\in\Lambda}CV(\lambda).\label{eq:app23}\end{equation}
\subsection*{Theoretical Framework -- Model Evaluation Metrics}
\begin{equation}\kappa_w=1-\frac{\sum_{a,b}w_{ab}O_{ab}}{\sum_{a,b}w_{ab}E_{ab}},\quad E_{ab}=O_{a+}O_{+b},\quad w_{ab}=\frac{(a-b)^2}{(K-1)^2}.\label{eq:app24}\end{equation}

\paragraph{Model Evaluation Metrics}
Multinomial log loss is $-n^{-1}\sum_{i,k}\mathbb I(Y_i=k)\log\widehat\pi_{ik}$, a strictly proper scoring rule \cite{gneiting2007strictly}. \\ Accuracy is: $n^{-1}\sum_i\mathbb I(Y_i=\widehat Y_i)$. \\Macro F1 averages the class-specific scores $2TP_k/(2TP_k+FP_k+FN_k)$, with a zero convention for undefined scores if adopted.\\
Weighted Cohen's kappa \cite{cohen1968weighted} is: Equation~\ref{eq:app24}.

For continuous responses, $\mathrm{MSE}=n^{-1}\sum_i(y_i-\widehat y_i)^2$ and $\mathrm{RMSE}=\sqrt{\mathrm{MSE}}$. Relative predictive skill is $1-\mathcal L_{model}/\mathcal L_{baseline}$ for positive baseline loss.

\subsection*{Theoretical Framework -- Non-Cooperative Game Theory}
\begin{equation}BR_i(s_{-i})=\arg\max_{s_i\in\mathcal S_i}u_i(s_i,s_{-i}).\label{eq:app25}\end{equation}
\begin{equation}u_i(s_i^*,s_{-i}^*)\geq u_i(s_i,s_{-i}^*)\quad\forall i,\;\forall s_i\in\mathcal S_i.\label{eq:app26}\end{equation}
\subsection*{Methodology -- Predictive Model Specification}
\begin{equation}\Delta s_{p,t}=100(s_{p,t}-s_{p,t-1}),\qquad m_{p,t}=|\Delta s_{p,t}|.\label{eq:app27}\end{equation}
\begin{equation}w_{p,j,t}=\frac{\widetilde I_{p,j,t}}{T_{p,t}},\qquad w_{-p,j,t}=\frac{\sum_{q\ne p}\widetilde I_{q,j,t}}{\sum_{q\ne p}T_{q,t}}.\label{eq:app28}\end{equation}
\begin{equation}\mathbf x_{p,t}=(\mathbf w_{p,t}^{\top},\mathbf w_{-p,t}^{\top},s_{p,t-1},\Delta s_{p,t-1})^{\top}\in\mathbb R^{42}.\label{eq:app29}\end{equation}
\subsection*{Methodology -- Direction Model}
\begin{equation}Y_{p,t}=\begin{cases}\text{Increase}&\Delta s_{p,t}>\epsilon,\\\text{Stable}&|\Delta s_{p,t}|\leq\epsilon,\\\text{Decrease}&\Delta s_{p,t}<-\epsilon.\end{cases}\label{eq:app30}\end{equation}
\begin{equation}\begin{aligned}\eta_{p,t,k}={}&\beta_{0,k}+\sum_{j=1}^{20}\beta^{Own}_{j,k}z^{Own}_{p,j,t}+\sum_{j=1}^{20}\beta^{Ext}_{j,k}z^{Ext}_{p,j,t}\\&+\beta_k^{LagShare}z^{LagShare}_{p,t}+\beta_k^{LagChange}z^{LagChange}_{p,t},\\
\pi_{p,t,k}={}&\frac{\exp(\eta_{p,t,k})}{\sum_h\exp(\eta_{p,t,h})}.\end{aligned}\label{eq:app31}\end{equation}
\subsection*{Methodology -- Magnitude Model}
\begin{equation}\widehat m_{p,t}=\widehat\beta_0+\sum_{r=1}^{42}\widehat\beta_r z_{p,t,r}.\label{eq:app32}\end{equation}
\subsection*{Methodology -- Model Training and Regularization}
\begin{equation}C^*=\arg\min_C\frac13\sum_{f=1}^3\mathrm{LogLoss}_f(C),\qquad \alpha^*=\arg\min_\alpha\frac13\sum_{f=1}^3\mathrm{MSE}_f(\alpha).\label{eq:app33}\end{equation}
\subsection*{Methodology -- Players and Feasible Strategies}
\begin{equation}L_{p,j}=\min_{t\in\mathcal T}w_{p,j,t},\qquad H_{p,j}=\max_{t\in\mathcal T}w_{p,j,t}.\label{eq:app34}\end{equation}
\begin{equation}\mathcal S_p=\{\mathbf w\in\mathbb R^{20}: L_{p,j}\leq w_j\leq H_{p,j},\ \sum_jw_j=1\}.\label{eq:app35}\end{equation}
\begin{equation}\mathbf w_p^{(0)}=\mathbf L_p+\gamma_p(\mathbf H_p-\mathbf L_p),\qquad \gamma_p=\frac{1-\sum_j L_{p,j}}{\sum_jH_{p,j}-\sum_jL_{p,j}}.\label{eq:app36}\end{equation}
\subsection*{Methodology -- Strategic Dependence and Payoffs}
\begin{equation}x^{Ext}_{AB,j,t}=\frac{B_{ON,t}w_{ON,j,t}+R_{j,t}}{B_{ON,t}+B_{R,t}},\qquad x^{Ext}_{ON,j,t}=\frac{B_{AB,t}w_{AB,j,t}+R_{j,t}}{B_{AB,t}+B_{R,t}}.\label{eq:app37}\end{equation}
\begin{equation}\begin{aligned}U_{p,t}(\mathbf w_{AB},\mathbf w_{ON})&=\sum_k v^k_{p,t}\widehat\pi^k_{p,t}\\&=\widehat m^+_{p,t}(\widehat\pi^{Inc}_{p,t}-\widehat\pi^{Dec}_{p,t}).\end{aligned}\label{eq:app38}\end{equation}
\subsection*{Methodology -- Best Responses and Numerical Equilibrium Algorithm}
\begin{equation}\widehat r_p(\mathbf w)=\max\{0,U_{p,t}(\widetilde{BR}_p(\mathbf w_{-p}),\mathbf w_{-p})-U_{p,t}(\mathbf w)\}.\label{eq:app39}\end{equation}
\subsection*{Limitations and Future Research Directions -- Directional Discrimination and Payoff Cancellation}
\begin{equation}
U_{p,t}
=
\widehat{m}_{p,t}
\left(
\widehat{\pi}_{p,t}^{Inc}
-
\widehat{\pi}_{p,t}^{Dec}
\right).
\label{eq:app40}\end{equation}
\begin{equation}
\widehat{\pi}_{p,t}^{Inc}
\approx
\widehat{\pi}_{p,t}^{Dec}
\quad\Longrightarrow\quad
U_{p,t}\approx 0,
\label{eq:app41}\end{equation}
\subsection*{Limitations and Future Research Directions -- Payoff Function Specification}
\begin{equation}
\begin{aligned}
U_{p,t}^{New}
={}&
\widehat{\pi}_{p,t}^{Inc}
\widehat{m}_{p,t}^{Inc}\\
&+
\widehat{\pi}_{p,t}^{Sta}
\widehat{\mu}_{p,t}^{Sta}\\
&-
\widehat{\pi}_{p,t}^{Dec}
\widehat{m}_{p,t}^{Dec},
\end{aligned}
\label{eq:app42}\end{equation}

where $\widehat{m}_{p,t}^{Inc}$ and
$\widehat{m}_{p,t}^{Dec}$ represent the predicted
conditional magnitudes of increasing and decreasing
outcomes, respectively, and $\widehat{\mu}_{p,t}^{Sta}$
represents the predicted signed change for stable outcomes.

\clearpage
\section{Supplementary Tables}
\subsection*{Methodology -- Missing Data Treatment}
\begin{table}[H]\centering\caption{Missing value imputation stages.}\begin{tabular}{lrr}\toprule
Imputation Stage & Values Imputed & Remaining Missing Values\\\midrule
Before Imputation & --- & 538\\ Initial Linear Interpolation &392&146\\ Additional Linear Interpolation&105&41\\ Linear Extrapolation&20&21\\ Zero-Value Imputation&21&0\\ Total&538&0\\\bottomrule\end{tabular}\label{tab:app1}\end{table}
\subsection*{Methodology -- Budget Consistency Adjustment}
\begin{table}[H]\centering\caption{Budget Consistency Before and After Adjustment}
\begin{tabular}{lrr}\toprule Metric&Before Adjustment&After Adjustment\\\midrule Mean Absolute Budget Error&0.987\%&0.0005\%\\ Maximum Absolute Budget Error&21.8167\%&0.0115\%\\\bottomrule\end{tabular}\label{tab:app2}\end{table}
\subsection*{Methodology -- Final Cleaned Dataset}
\begin{table}[H]\centering\caption{Summary of the Final Cleaned Dataset}
\begin{tabular}{ll}\toprule Attribute&Description\\\midrule Number of Observations&4200\\ Number of Provinces&10\\ Number of Sectors&20\\ Time Period&2006--2026\\ Missing Capital Expenditure Values&0\\ Missing Rate&0\%\\ Mean Absolute Budget Error&Approximately 0.0005\%\\\bottomrule\end{tabular}\label{tab:app3}\end{table}
\subsection*{Methodology -- Model Training and Regularization}
\begin{table}[H]\centering\caption{Temporal validation design}\begin{tabular}{ccccc}\toprule Fold&Training years&Validation years&Training $n$&Validation $n$\\\midrule 1&2008--2012&2013--2015&50&30\\2&2008--2015&2016--2018&80&30\\3&2008--2018&2019--2020&110&20\\\bottomrule\end{tabular}\label{tab:app4}\end{table}

\clearpage
\section{Supplementary Figures}
\subsection*{Introduction -- NAICS Classification}
\subsection*{Theoretical Framework -- Temporal Cross-Validation}
\begin{figure}[H]\centering
\includegraphics[width=.78\linewidth]{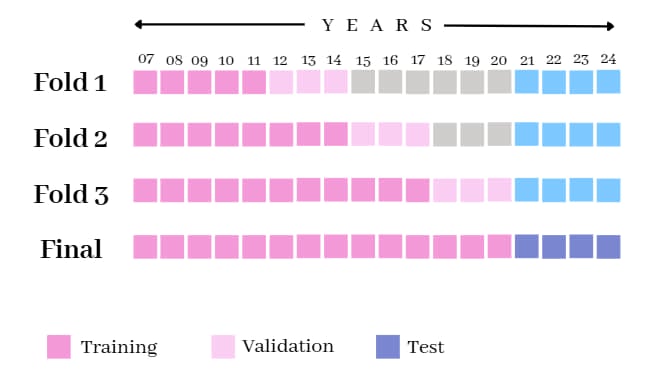}
\caption{Conceptual expanding-window cross-validation. Blue: training; orange: validation; light gray: unused; dark gray: held-out test. Blocks do not represent actual years.}\label{fig:cv}
\end{figure}
\subsection*{Methodology -- Budget Consistency Adjustment}
\begin{figure}[H]\centering\includegraphics[width=.78\linewidth]{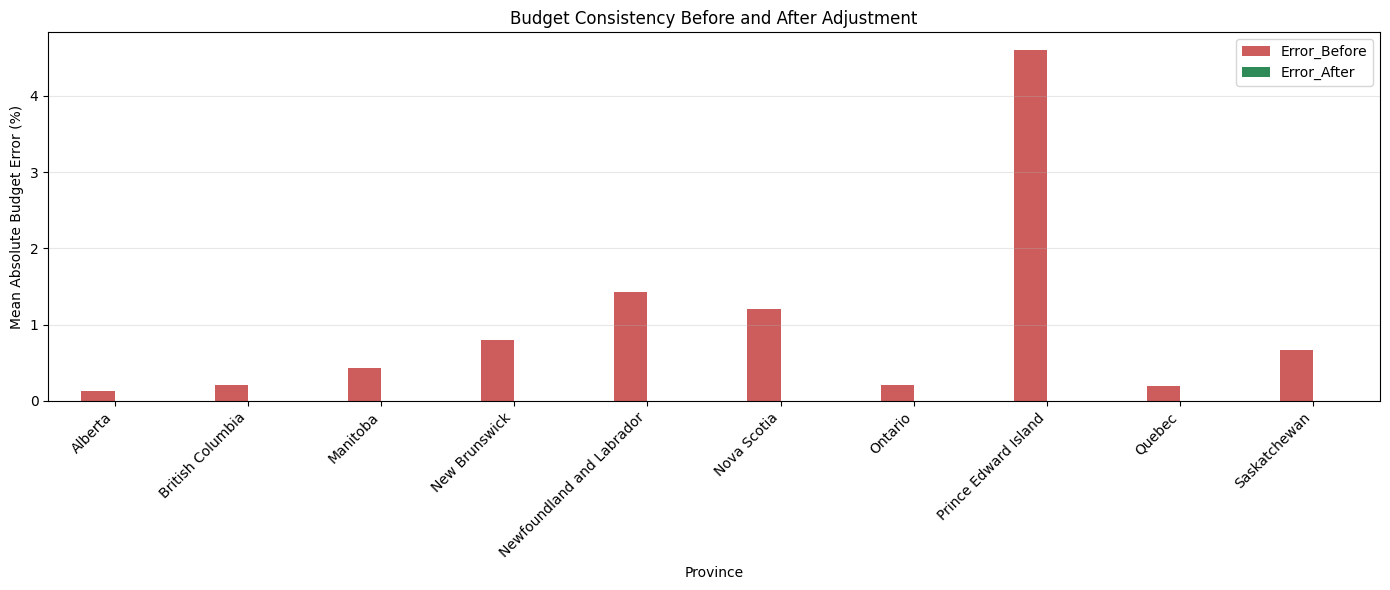}\caption{Mean absolute budget error by province.}\label{fig:app3}\end{figure}
\subsection*{Methodology -- Best Responses and Numerical Equilibrium Algorithm}
\begin{figure}[H]\centering
\includegraphics[width=.78\linewidth]{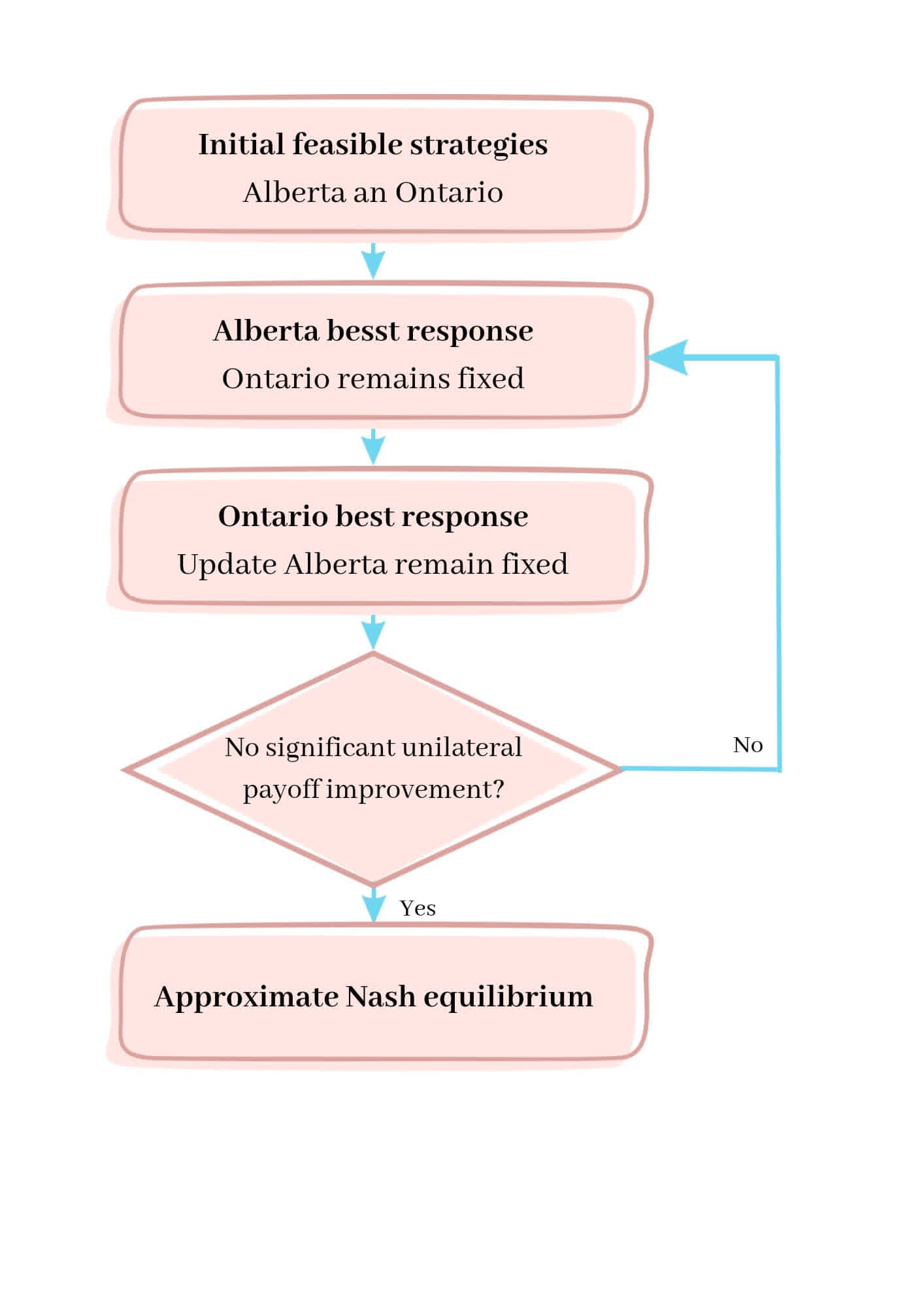}\caption{Iterative best-response workflow. Failed optimization or the iteration limit terminates the search.}\label{fig:app4}\end{figure}

\subsection*{Results -- Odds Ratio Analysis}
\begin{figure}[H]
    \centering
    \includegraphics[width=.78\linewidth]
    {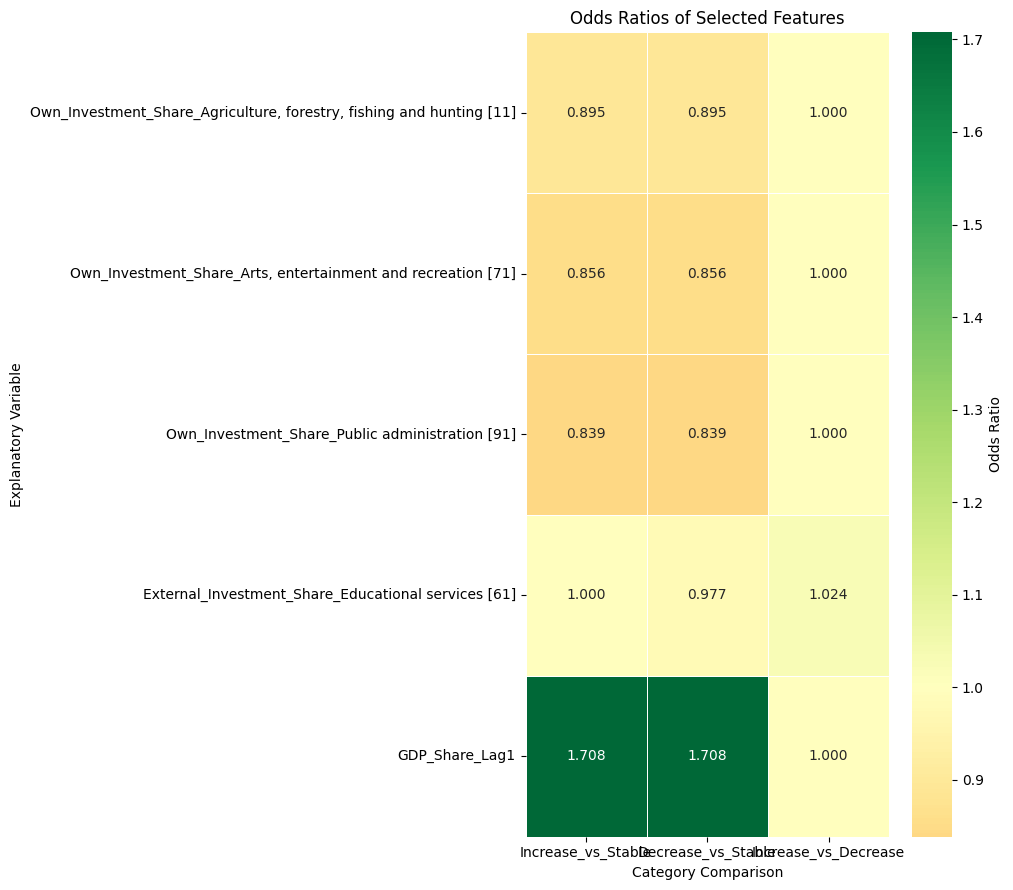}
    \caption{Estimated odds ratios for the explanatory
    variables retained by the Multinomial LASSO model.
    Each odds ratio corresponds to a one-standard-deviation
    increase in the corresponding explanatory variable.}
    \label{fig:odds_ratios}
\end{figure}
\subsection*{Results -- Magnitude Model}
\begin{figure}[H]\centering\includegraphics[width=.78\linewidth]{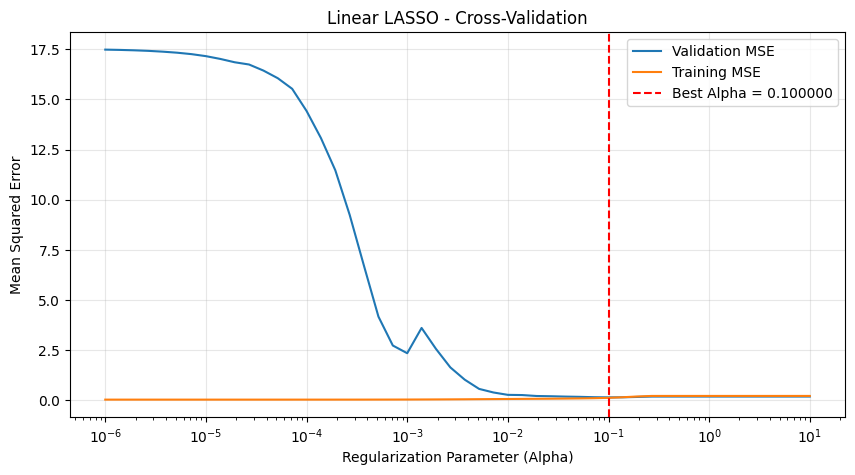}\caption{Magnitude model regularization search from the final notebook.}\label{fig:app7}\end{figure}
\subsection*{Results -- Annual Numerical Equilibria}
\begin{figure}[H]\centering\includegraphics[width=.78\linewidth]{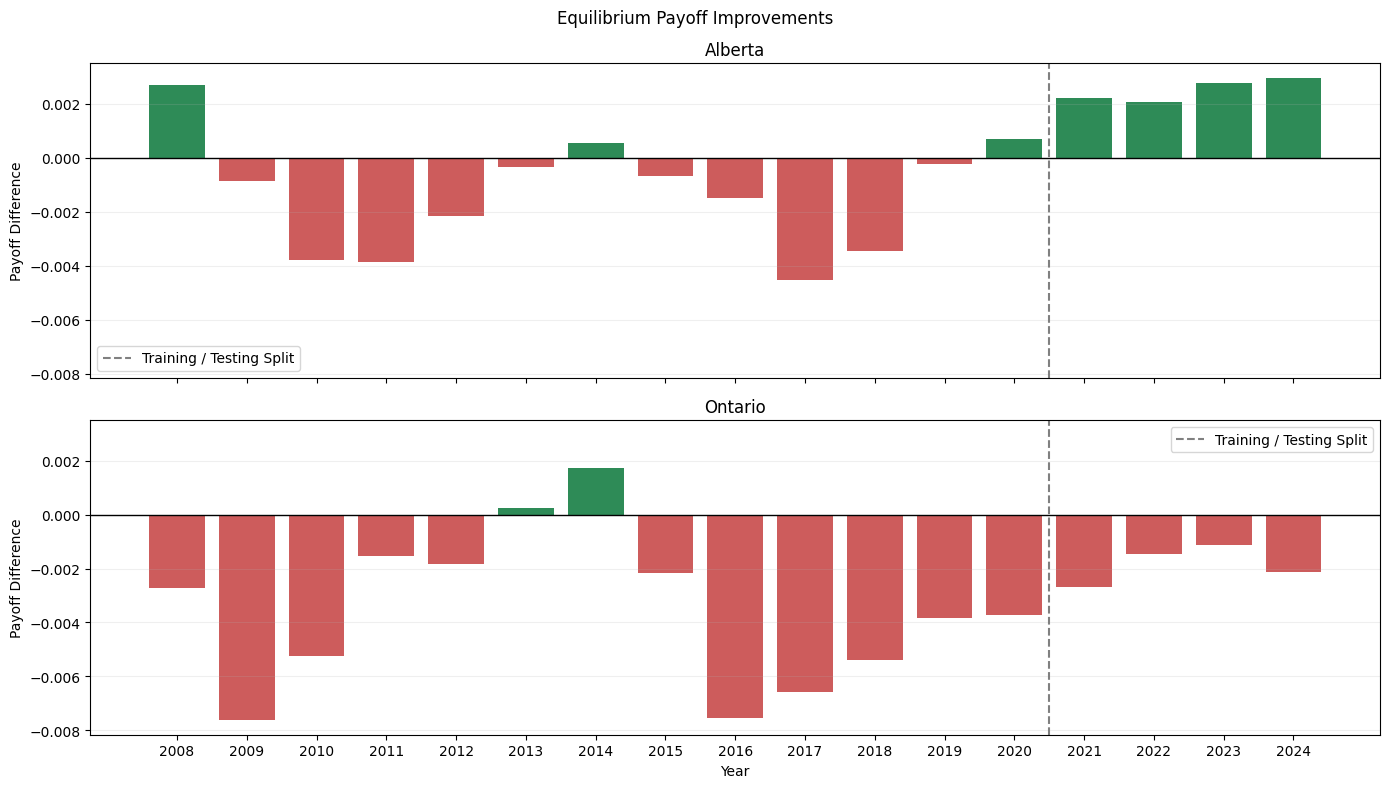}\caption{Equilibrium minus historical model-based payoffs.}\label{fig:app8}\end{figure}
\begin{figure}[H]\centering\includegraphics[width=\linewidth]{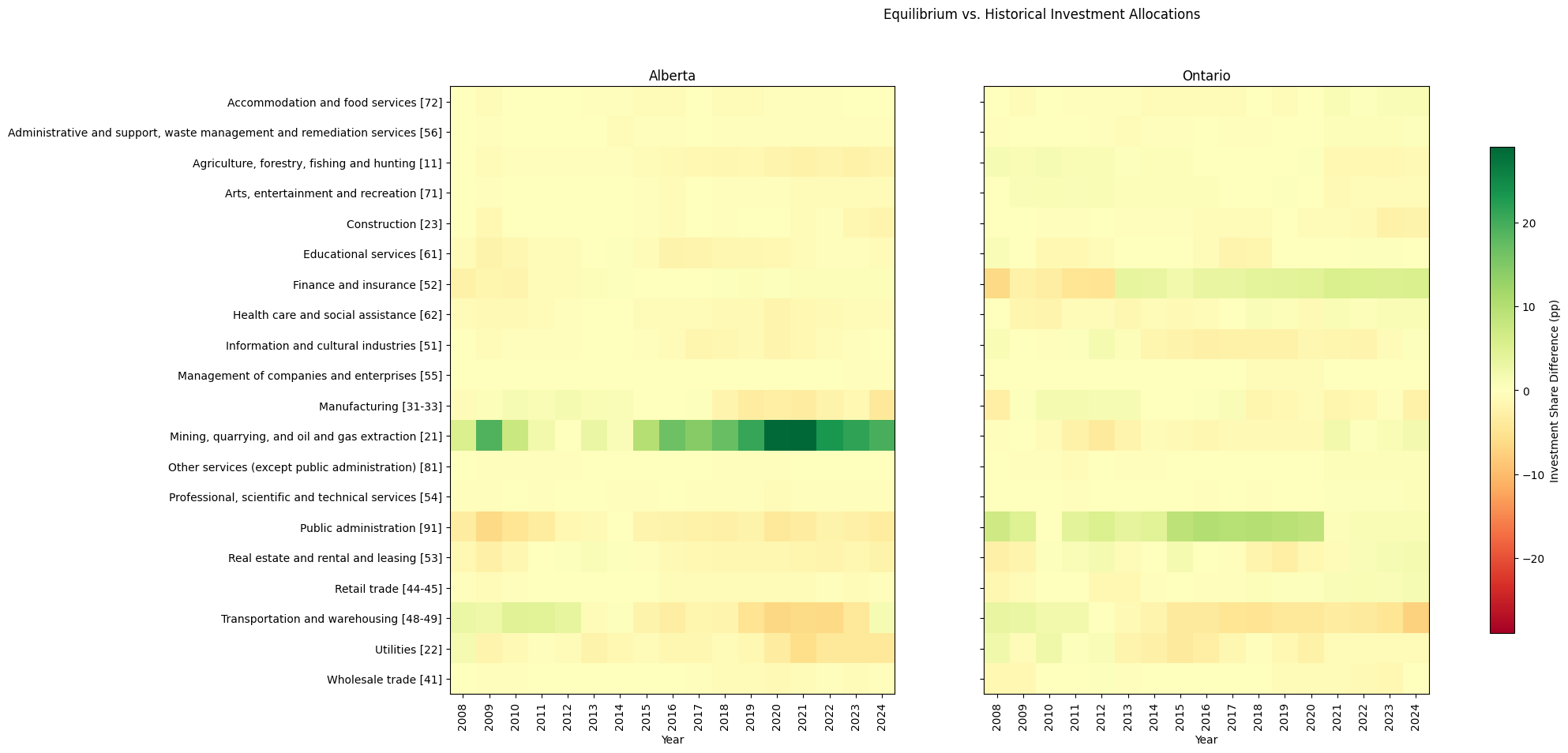}\caption{Sectoral allocation differences between numerical equilibria and historical strategies.}\label{fig:app9}\end{figure}
\clearpage
\section{Use of Artificial Intelligence}

Artificial intelligence (AI) tools were used throughout
this project as complementary resources to support
academic writing, mathematical presentation, statistical
interpretation, computational implementation, and
interactive data visualization.

\paragraph{Academic Writing and Mathematical Presentation.}

AI tools assisted in improving grammar, refining lengthy
sections of text, and enhancing the clarity, coherence,
and readability of the report. Additionally, they were
used to improve the formatting and presentation of
complex mathematical expressions, making the theoretical
and methodological developments more visually accessible
and easier for readers to understand.

\paragraph{Statistical Interpretation and Critical Analysis.}

AI was used as a complementary resource to critically
review the interpretation of statistical results,
identify potential misinterpretations, and develop a
deeper understanding of the methodological limitations
of the proposed framework. This support also contributed
to exploring potential improvements and identifying
directions for future research.

\paragraph{Computational Implementation and Debugging.}

During the computational development of the project,
AI tools assisted in identifying and implementing
Python libraries that facilitated the numerical
optimization procedures required to estimate Nash
equilibrium strategies.

They also supported the debugging process by helping
identify package compatibility issues, programming
errors, and inconsistencies within individual functions
and the overall computational workflow.

Furthermore, AI assisted in the implementation of
Python visualization libraries to produce informative
figures that facilitated the communication and
interpretation of the project's methodology and results.

\paragraph{Interactive Report Development.}

AI tools contributed to the development of the
interactive report by assisting in the integration
and organization of multiple analytical components
into informative figures, tables, and interactive
visualizations.

Particular emphasis was placed on improving visual
clarity, facilitating the rapid interpretation of
results, and making the project's statistical and
game-theoretic concepts more accessible to readers
who may not be familiar with specialized mathematical
and statistical terminology.

\paragraph{Academic Responsibility.}

AI was used as a supporting tool rather than as a
substitute for independent statistical reasoning,
methodological decision-making, or critical analysis.
The authors retain full responsibility for the
methodology, computational implementation,
interpretation of results, and conclusions presented
in this study.

\section{Data, Code and Interactive Report}
The source code, datasets, computational notebooks and interactive report are available in the project repository:
\begin{center}\href{https://github.com/Stephanie-Daniella/Do-investment-allocations-add-predictive-information-about-GDP-share-changes-/tree/main}{GitHub project repository}\end{center}
The repository provides the computational materials supporting the data preparation, predictive modeling and game-theoretic analysis described in this report.

\end{document}